\documentclass[aps,pra,11pt,amsmath,amssymb,tightenlines,superscriptaddress,notitlepage,nofootinbib,onecolumn,a4paper]{revtex4-1}

\usepackage[left=2.2cm,right=2.2cm,top=2.2cm,bottom=2cm]{geometry}
\usepackage{graphicx}
\usepackage[dvipsnames,svgnames]{xcolor}
\usepackage{bm,bbm}% 
\usepackage{braket}
\usepackage{amsthm,amsmath,amssymb,amsbsy}
\usepackage{enumerate}
\usepackage[shortlabels]{enumitem}
\usepackage{booktabs,multirow,moresize}
\usepackage{mathtools,mathrsfs,bbding}
\usepackage[percent]{overpic}
\usepackage{microtype}
\usepackage{subcaption}

\usepackage{float} %%% force figure [H] but messes things up otherwise

\usepackage{chngcntr}

\usepackage[T1]{fontenc}
\usepackage[utf8]{inputenc}

\definecolor{darkred}{rgb}{0.57,0,0.12}
\usepackage[colorlinks=true, linkcolor=MidnightBlue, urlcolor=MidnightBlue, citecolor=MidnightBlue]{hyperref}

\usepackage{cleveref}

\let\nc\newcommand

\let\mathscr\relax
\usepackage{newpxtext,newpxmath}
\usepackage[cal=cm]{mathalfa}

\hypersetup{
    bookmarksnumbered=true, 
    breaklinks=true,
    unicode=false, 
    pdfstartview={FitH}, 
    pdfnewwindow=true, 
    colorlinks=true, 
    allcolors=MidnightBlue!70!black!70!TealBlue
}

\nc{\note}[1]{{\color{blue!90!black} #1}}
\nc{\noteb}[1]{{\color{red!80!black}\textbf{#1}}}

\nc{\incoh}[1]{{\mathcal{C}^{(#1-1)}}}
\nc{\produc}[1]{{\mathcal{P}^{(#1)}}}

\nc{\cmin}{c_{\min}}
\nc{\CG}{C_{\text{GME}}}

\nc{\gram}[1]{G^{(#1)}}

\nc{\pen}{^{-1}}

\DeclareMathOperator{\Tr}{Tr}

\DeclareMathOperator{\NN}{NN}

\DeclareMathOperator{\aff}{aff}

\nc{\psic}{\psi^{c}}
\nc{\two}[1]{\underline{2^{d-#1}}}

\nc{\Hanc}{\mathcal{H}_{\text{anc}}}
\nc{\psianc}{\psi_{\text{anc}}}
\nc{\lampow}{\lambda^{1/d}}

\nc{\norm}[2]{\left\lVert#1\right\rVert_{#2}}
\nc{\proj}[1]{\ket{#1}\!\bra{#1}}
\nc{\pro}[1]{#1 #1^\dagger}
\nc{\lnorm}[2]{\left\lVert#1\right\rVert_{\ell_{#2}}}

\nc{\VV}{V^{\,\C}_\Sp}

\nc{\R}{\mathcal{R}}
\nc{\W}{\mathcal{W}}
\nc{\T}{\mathcal{T}}
\nc{\B}{\mathcal{B}}
\nc{\C}{\mathcal{C}}
\nc{\U}{\mathcal{U}}
\nc{\E}{\mathcal{E}}
\nc{\EE}{\mathbb{E}}
\nc{\K}{\mathcal{K}}
\nc{\V}{\mathcal{V}}
\nc{\X}{\mathcal{X}}
\nc{\F}{\mathcal{F}}
\nc{\Z}{\mathcal{Z}}
\nc{\G}{\mathcal{G}}
\nc{\D}{\mathcal{D}}

\nc{\Y}{\mathcal{Y}}

\nc{\M}{\mathcal{M}}
\nc{\N}{\mathcal{N}}
\nc{\I}{\mathcal{I}}
\nc{\Q}{\mathbb{Q}}
\nc{\RR}{\mathbb{R}}
\nc{\CC}{\mathbb{C}}

\nc{\HH}{\mathbb{H}}
\nc{\MM}{\mathbb{M}}
\nc{\DD}{\mathbb{D}}
\renewcommand{\NN}{\mathbb{N}}

\nc{\J}{\mathcal{J}}

\nc{\FF}{\mathbb{F}}

\newcommand\ceil[1]{\left\lceil#1\right\rceil}

\let\succc\succ

\nc{\mleq}{\preceq}
\nc{\mgeq}{\succeq}
\nc{\mle}{\prec}
\nc{\mge}{\succc}

\renewcommand{\succ}{{\mathrm{succ}}}

\nc{\CPTP}{{\mathrm{CPTP}}}
\nc{\CP}{{\mathrm{CP}}}
\nc{\CPTN}{{\mathrm{CPTN}}}

\nc{\ext}[1]{\operatorname{ext}\left(#1\right)}

\nc{\<}{\left\langle}

\renewcommand{\bar}{\;\rule{0pt}{9.5pt}\right|\;}

\nc{\lset}{\left\{\left.}
\nc{\rset}{\right\}}

\nc{\ve}{\varepsilon}

\nc{\cbraket}[1]{\left|\braket{#1}\right|}

\nc{\id}{\mathbbm{1}}
\nc{\idc}{\mathrm{id}}

\nc{\RHS}{(\mathrm{RHS})}

\nc{\mnorm}[1]{\norm{#1}{[m]}}
\nc{\knorm}[1]{\norm{#1}{(k)}}

\theoremstyle{plain}

\newtheorem{theorem}{Theorem}

\newtheorem{lemma}[theorem]{Lemma}

\theoremstyle{definition}

\let\oldproofname\proofname
\renewcommand{\proofname}{\rm\bf{\oldproofname}}

\makeatletter
\renewenvironment{proof}[1][\proofname]{\par
\pushQED{\qed}%
\normalfont \topsep6\p@\@plus6\p@\relax
\trivlist
\item\relax
{\bfseries  
#1\@addpunct{.}}\hspace\labelsep\ignorespaces 
}{%
\popQED\endtrivlist\@endpefalse
}
\makeatother

\nc{\lsetr}{\left\{\,}
\nc{\rsetr}{\right.\right\}}
\nc{\barr}{\;\rule{0pt}{9.5pt}\left|\;}
\nc{\ketbra}[2]{\ket{#1}\!\bra{#2}}

\nc{\prob}{\mathrm{prob}}

\nc{\eqt}[1]{\stackrel{\mathclap{\mbox{\scriptsize #1}}}{=}}

\nc{\wt}{\widetilde}

\nc{\Rmax}{R_{\max}}
\nc{\Pmax}{R_{\max}}
\nc{\Qmin}{Q_{\min}}
\nc{\Qmax}{V_{\FF}}
\nc{\Qmaxa}{V_{\aff(\FF)}}
\nc{\Rs}{R_{s}}

\nc{\RW}{\Omega_\F}

\nc{\din}{d_\mathrm{in}}
\nc{\dout}{d_\mathrm{out}}

\nc{\gbar}{,\;}

\nc{\rhos}{\rho'}

\nc{\Hh}{\wt{H}}

\nc{\HP}{\Xi}

\nc{\bb}{{\bullet\bullet}}
\nc{\phim}{{\phi_{\star}}}

\let\epsilon\varepsilon

\nc{\PPTP}{{\rm PPTP}}

\nc{\wtD}{\wt{D}}

 \nc{\ba}{\begin{equation}\begin{aligned}}
\nc{\ea}{\end{aligned}\end{equation}}

\let\textleq\relax

\let\texteq\relax

\newcommand{\texteq}[1]{\stackrel{\mathclap{\scriptsize \mbox{#1}}}{=}}
\newcommand{\textleq}[1]{\stackrel{\mathclap{\scriptsize \mbox{#1}}}{\leq}}

\usepackage[most,breakable]{tcolorbox}
\renewenvironment{boxed}[1][white]%
  {\expandafter\ifstrequal\expandafter{#1}{filled}{\begin{tcolorbox}[colback=MidnightBlue!70!black!70!TealBlue!2!white,colframe=MidnightBlue!70!black!70!TealBlue!30!white,breakable,enhanced,left=5.75pt,right=5.75pt,grow sidewards by=10pt]}{\begin{tcolorbox}[colback=white,colframe=gray!15,breakable,enhanced,left=5.75pt,right=5.75pt,grow sidewards by=10pt]}}%
  {\end{tcolorbox}}

\nc{\rrho}{\widetilde{\rho}}

\nc{\abs}[1]{\left|#1\right|}

\begin{document}

\title{Trace distance as the unique extension of total variation distance}

\author{Bartosz Regula}
\email{bartosz.regula@gmail.com}
\affiliation{Mathematical Quantum Information RIKEN Hakubi Research Team, RIKEN Pioneering Research Institute (PRI) and RIKEN Center for Quantum Computing (RQC), Wako, Saitama 351-0198, Japan}

\begin{abstract}
Extensions of classical distance measures to quantum states are not unique in general, typically yielding broad families of divergences that do not single out a unique quantum equivalent.
In particular, the commonly used trace distance corresponds to the minimal extension of the classical total variation distance that obeys the data processing inequality, but other such extensions are known to exist. 
Here we show that simply requiring the extension to be a valid metric, i.e.\ to obey the triangle inequality, suffices to identify the trace distance as the unique extension of total variation distance to quantum~states.
\end{abstract}

\maketitle

%%%%%%%%%%%%%%%%%%%%%%%%%%%%%%%%%%%%%%%%%%%%%%%%%%%%%%%%%%%%%%%%%
%%%%%%%%%%%%%%%%%%%%%%%%%%%%%%%%%%%%%%%%%%%%%%%%%%%%%%%%%%%%%%%%%
%%%%%%%%%%%%%%%%%%%%%%%%%%%%%%%%%%%%%%%%%%%%%%%%%%%%%%%%%%%%%%%%%
%%%%%%%%%%%%%%%%%%%%%%%%%%%%%%%%%%%%%%%%%%%%%%%%%%%%%%%%%%%%%%%%%
%%%%%%%%%%%%%%%%%%%%%%%%%%%%%%%%%%%%%%%%%%%%%%%%%%%%%%%%%%%%%%%%%
%%%%%%%%%%%%%%%%%%%%%%%%%%%%%%%%%%%%%%%%%%%%%%%%%%%%%%%%%%%%%%%%%
%%%%%%%%%%%%%%%%%%%%%%%%%%%%%%%%%%%%%%%%%%%%%%%%%%%%%%%%%%%%%%%%%
%%%%%%%%%%%%%%%%%%%%%%%%%%%%%%%%%%%%%%%%%%%%%%%%%%%%%%%%%%%%%%%%%
%%%%%%%%%%%%%%%%%%%%%%%%%%%%%%%%%%%%%%%%%%%%%%%%%%%%%%%%%%%%%%%%%
%%%%%%%%%%%%%%%%%%%%%%%%%%%%%%%%%%%%%%%%%%%%%%%%%%%%%%%%%%%%%%%%%
%%%%%%%%%%%%%%%%%%%%%%%%%%%%%%%%%%%%%%%%%%%%%%%%%%%%%%%%%%%%%%%%%

%\tableofcontents

Quantum definitions of divergences --- that is, functions that quantify statistical distance between probability distributions --- are expected to generalise the properties of their classical counterparts~\cite{rubboli_2026-2}. The non-commutative character of quantum states, however, means that extensions of classical divergences to quantum states need not be unique~\cite{petz_1996,lesniewski_1999,matsumoto_2018,tomamichel_2016,hiai_2017}. A prominent formalisation of such extensions is due to Matsumoto~\cite{matsumoto_2018}: given a divergence $\DD(p\|q)$ between classical distributions, one defines its \emph{minimal} (measured) and \emph{maximal} extensions to quantum states~as
\begin{equation}\begin{aligned}
  \DD_{\min}(\rho\|\sigma) &\coloneqq \sup \lset \DD(p\|q) \bar p = \M(\rho), \; q = \M(\sigma),\; \M \in \CPTP \rset,\\
  \DD_{\max}(\rho\|\sigma) &\coloneqq \inf \lset \DD(p\|q) \bar \N(p) = \rho,\; \N(q) = \sigma,\; \N \in \CPTP \rset,
\end{aligned}\end{equation}
where, for finite-dimensional quantum states $\rho$ and $\sigma$, the optimisation is over all finite-dimensional probability distributions $p$ and $q$ (equivalently, commuting quantum states) and over all quantum channels $\M$ or $\N$. As $p$ and $q$ here are always taken to be classical, in case of $\DD_{\min}$ the channel optimisation reduces to the set of measurement (quantum--classical) channels, while in the case of $\DD_{\max}$ to all classical--quantum preparation channels. 
Any extension of $\DD$ that obeys the data processing inequality, i.e.\ $\DD(\E(\rho)\|\E(\sigma)) \leq \DD(\rho\|\sigma)$ for all quantum channels $\E$, must satisfy $\DD_{\min}(\rho\|\sigma) \leq \DD(\rho\|\sigma) \leq \DD_{\max}(\rho\|\sigma)$. 
For most divergences of interest, the two extensions are strictly different whenever $\rho$ and $\sigma$ do not commute~\cite{hiai_1991,berta_2017-1,matsumoto_2018,hiai_2017}. 

The data processing inequality itself is a basic requirement that reflects the intended role of divergences as quantifiers of distinguishability of quantum states, entailing that they should not be increased by processing the states with quantum channels.
In this context, the definition $\DD_{\min}$ may appear the most natural: since measurements are the only way to access the statistical content of quantum states in practice, it makes sense to quantify their distinguishability through post-measurement statistics, and this leads precisely to the minimal extension. Some commonly-encountered divergences such as the trace distance or the infidelity are indeed the minimal extensions of their classical counterparts~\cite{helstrom_1969,holevo_1973,fuchs_1995}. 
However, there is no a priori reason to restrict oneself to minimal extensions, and in fact it is known that minimal extensions are not the only ones that play prominent roles in quantum information. 
The quantum relative entropy $D(\rho\|\sigma)$, while not the minimal extension per se, is the minimal additive extension of the Kullback--Leibler divergence~\cite{matsumoto_2010} and attains an operational meaning in the asymptotic study of quantum hypothesis testing~\cite{hiai_1991}; however, a more refined analysis of this task~\cite{audenaert_2008} reveals that the large-deviation properties of hypothesis testing errors are governed by the family of Petz--R\'enyi divergences~\cite{petz_1986}, which are neither minimal nor maximal extensions of classical R\'enyi relative entropies~\cite{hiai_1994,hiai_2017}.
The local behaviour of $D(\rho\|\sigma)$ is instead determined by the quantum $\chi^2$ divergence based on the Bogoliubov--Kubo--Mori metric~\cite{lesniewski_1999}, again neither the minimal nor the maximal extension; indeed, the whole range of extensions of metrics and $\chi^2$ divergences finds use in the study of quantum information~\cite{petz_1996,lesniewski_1999,temme_2010,george_2026}.
Already Holevo~\cite{kholevo_1972} observed that other extensions of the infidelity may have similar properties and be equally useful for certain problems. 
Also the maximal extensions of relative entropies~\cite{matsumoto_2018}, represented in particular by the Belavkin--Staszewski relative entropy~\cite{belavkin_1982}, can be encountered as convenient bounds~\cite{hiai_2017,fang_2021,bluhm_2025,regula_2026-2}. 
This zoo of information measures --- while an endless source of entertainment from a mathematical perspective --- is often conceptually troublesome, as it prevents an unambiguous selection of unique definitions of quantum divergences.

\subsection*{Main result}

Here we focus on what is perhaps the most fundamental statistical distance, the total variation distance $T(p,q) = \frac12 \norm{p-q}{1}$. 
One candidate for its quantum extension is the trace distance $\frac12 \norm{\rho-\sigma}{1}$, where $\|\cdot\|_1$ is the Schatten 1-norm. 
Studied already in the early works of Helstrom~\cite{helstrom_1969} and Holevo~\cite{holevo_1973}, the trace distance is indeed always attained by a measurement, making it the minimal quantum extension of the total variation distance and thus endowing it with its celebrated operational interpretation in state discrimination. 
The maximal extension of total variation distance was studied by Matsumoto in~\cite[Sec.~8]{matsumoto_2018}. He showed $T_{\max}$ to be strictly larger than the trace distance for some states, 
and observed that it has some not-too-favourable properties; it does not, for example, obey the triangle inequality~\cite[Proposition~18]{matsumoto_2010-1}, and for all distinct pure states $\ket\psi$ and $\ket\phi$ it holds that $T_{\max}(\proj{\psi}, \proj{\phi}) = 1$. 
This could suggest that maximal extensions, while still obeying the data processing inequality, may be too large to be `good' measures of distance. 
One may nevertheless study operational tasks in terms of such a distance, understanding it as a conservative, worst-case extension of the classical one; indeed, this leads to operational connections with maximal relative entropies~\cite{regula_2026-2}. 
However, one could also hope that there exists a condition that would naturally rule out extensions that do not satisfy properties expected of a distance, ideally selecting for the quantum trace distance over other possible definitions.

We shall now show that imposing that the quantum extension should obey the triangle inequality %--- which is certainly natural if such an extension is to function as a distance --- 
is enough to rule out all pathological behaviour and identify the trace distance as the \emph{unique} extension of the classical trace distance. This collapses the spectrum of extensions for this important distinguishability measure to a single quantum distance, contrasting with the majority of other quantum divergences, which do not appear to be singled out by a sole assumption as simple as this. 

Our approach here is inspired by ideas that were already present in Matsumoto's works~\cite{matsumoto_2010-1,matsumoto_2018}; the result below takes them to their logical conclusion. 
In a related direction, we also make note of the work~\cite{ferradini_2025} concerned with axiomatically defining security criteria for quantum key distribution, where --- although the trace distance is not uniquely singled out --- one can notice similar constructions based on the triangle inequality playing an important role too.

\begin{boxed}
\begin{theorem}
Let $T(\rho,\sigma)$ be any function on quantum states that satisfies the following properties:
\begin{enumerate}[(1)]
\item It reduces to the total variation distance for all commuting states, i.e.\ $T(p,q) = \frac12 \norm{p-q}{1}$.
\item It obeys the data processing inequality, i.e.\ $T(\rho,\sigma) \geq T(\E(\rho),\E(\sigma))$ for all quantum channels $\E$.
\item It satisfies the triangle inequality, i.e. $T(\rho,\sigma) \leq T(\rho,\omega) + T(\omega,\sigma)$ for all states $\omega$.
\end{enumerate}
Then\vspace*{-.6\baselineskip}
\begin{equation}\begin{aligned}
  T(\rho,\sigma) = \frac12 \norm{\rho-\sigma}{1}.
\end{aligned}\end{equation}
\end{theorem}
\end{boxed}
\begin{proof}
Properties (1) and (2) immediately imply that
\begin{equation}\begin{aligned}
  \frac12 \norm{\rho-\sigma}{1} = T_{\min}(\rho,\sigma) \leq T(\rho,\sigma) \leq T_{\max}(\rho,\sigma).
\end{aligned}\end{equation}
To see this explicitly, notice that the inequality $T(\rho,\sigma) \geq T_{\min}(\rho,\sigma)$ follows since $T(\rho,\sigma) \geq T(\M(\rho),\M(\sigma))$ holds for any measurement channel $\M$ by the data processing inequality for $T$, and hence the same holds also for the supremum over all $\M$, which is precisely the definition of $T_{\min}$. Further, the inequality $T_{\min}(\rho,\sigma) \geq \frac12 \norm{\rho-\sigma}{1}$ follows by choosing the measurement $\{ \Pi_+, \id - \Pi_+ \}$ where $\Pi_+$ is the projection onto the positive part of $\rho-\sigma$. The upper bound is analogous, since $T(\rho,\sigma) = T(\N(p),\N(q)) \leq T(p,q)$ holds for any feasible $(\N,p,q)$ in the definition of $T_{\max}$, and hence also for their infimum. 

We thus set out to prove that $T(\rho,\sigma) \leq \frac12 \norm{\rho-\sigma}{1}$.

Assume first that the claim is true for all full-rank states. For any rank-deficient $\rho$ and $\sigma$, define their full-rank approximations
\begin{equation}\begin{aligned}
  \rho' \coloneqq (1-\delta) \rho + \delta \frac{\id}{d}, \qquad \sigma' \coloneqq (1-\delta) \sigma + \delta \frac{\id}{d}
\end{aligned}\end{equation}
with $\delta \in (0,1)$ arbitrary. Then
\begin{equation}\begin{aligned}
  T(\rho,\sigma) &\textleq{(i)} T(\rho, \rho') + T(\sigma',\sigma) + T(\rho',\sigma') \\
  &\texteq{(ii)} \frac12 \norm{\rho - \rho'}{1} + \frac12 \norm{\sigma' - \sigma}{1} + \frac12 \norm{\rho' - \sigma'}{1}\\
  &= \delta \frac12 \norm{\rho - \frac{\id}{d}}{1} + \delta \frac12 \norm{\sigma - \frac{\id}{d}}{1} + \frac12 \norm{(1-\delta) \rho - (1-\delta)\sigma}{1} \\
  &\leq 2 \delta +  (1-\delta)  \,\frac12 \norm{\rho - \sigma}{1},
\end{aligned}\end{equation}
where in (i) we used the triangle inequality (Property (3)) and in (ii) we invoked the commuting case (Property (1)) together with the hypothesis that $T(\rho',\sigma')=\frac12 \norm{\rho'-\sigma'}{1}$ as $\rho', \sigma' > 0$. The claimed inequality follows in the limit $\delta \to 0$. It thus remains to prove the statement for full-rank states.

To establish this, we will make use of a convenient variational form for the maximal extension of total variation distance shown by Matsumoto~\cite{matsumoto_2018}, which we rephrase here as
\begin{equation}\begin{aligned}\label{eq:matsu_tracedist}
    T_{\max}(\rho,\sigma) %&\coloneqq \inf \lset \frac12 \norm{p - q}{1}  \bar \N(p) = \rho,\; \N(q) = \sigma,\; \N \in \mathrm{CPTP} \rset\\
   % &\hphantom{:}= \frac12 \Big( \!\Tr \rho + \Tr \sigma - 2 \sup \lset \Tr M \bar M \geq 0,\; \rho \geq M,\; \sigma \geq M \rset\! \Big)\\
    %&\hphantom{:}
    = \inf \lset \Tr Q \bar Q \geq 0,\; \rho - \sigma \leq Q \leq \rho \rset.
\end{aligned}\end{equation}
A proof of this formulation, following Matsumoto's, is included in Appendix~\ref{app:matsu} for completeness.

Take now any $\rho, \sigma > 0$ and let $\ve \coloneqq \frac{1}{n}$ for some $n \in \NN$ that we will fix shortly. Define
\begin{equation}\begin{aligned}
  \rho_k \coloneqq (1-k \ve) \,\rho + k \ve \, \sigma,
\end{aligned}\end{equation}
noting that $\rho_0 = \rho$ and $\rho_n = \sigma$. 
Consider that for any $k \in \{0, \ldots, n-1\}$ we have
\begin{equation}\begin{aligned}\label{eq:cond1}
  \rho_{k} - \rho_{k+1} &= \ve (\rho - \sigma)\\
  &\leq \ve (\rho - \sigma)_+
\end{aligned}\end{equation}
where $(\rho-\sigma)_+$ denotes the positive part of the self-adjoint operator $\rho-\sigma$, and furthermore
\begin{equation}\begin{aligned}
  \rho_{k} &\geq (1 - k \ve) \lambda_{\min}(\rho) \id + k \ve \, \lambda_{\min}(\sigma) \id\\
  &\geq \min\! \big\{ \lambda_{\min}(\rho), \lambda_{\min}(\sigma) \big\} \id\\
  &\geq \min \!\big\{ \lambda_{\min}(\rho), \lambda_{\min}(\sigma) \big\} (\rho - \sigma)_+,
\end{aligned}\end{equation}
with the last line evident from the fact that $\Tr(\rho-\sigma)_+ = \frac12 \Tr(\rho-\sigma) + \frac12 \Tr \left| \rho-\sigma \right| = \frac12\norm{\rho-\sigma}{1} \leq 1$. 
Thus, if we choose
\begin{equation}\begin{aligned}
  n \coloneqq \ceil{ \frac{1}{\min \!\big\{ \lambda_{\min}(\rho), \lambda_{\min}(\sigma) \big\}} }
\end{aligned}\end{equation}
we ensure that $\ve = \frac{1}{n} \leq \min\! \big\{ \lambda_{\min}(\rho), \lambda_{\min}(\sigma) \big\}$ and hence that
\begin{equation}\begin{aligned}\label{eq:cond2}
  \rho_{k} \geq \ve (\rho - \sigma)_+.
\end{aligned}\end{equation}
Recalling now the variational form of Matsumoto's maximal trace distance in~\eqref{eq:matsu_tracedist}, namely
\begin{equation}\begin{aligned}
  T_{\max}(\rho_k, \rho_{k+1}) = \inf \lset \Tr Q \bar Q \geq 0, \, \rho_k - \rho_{k+1} \leq Q \leq \rho_k \rset,
\end{aligned}\end{equation}
we can notice that equations~\eqref{eq:cond1} and~\eqref{eq:cond2} together tell us that $Q \coloneqq \ve (\rho - \sigma)_+$ is a feasible solution for this optimisation problem. This entails that
\begin{equation}\begin{aligned}
  T(\rho_k, \rho_{k+1}) &\leq T_{\max}(\rho_k, \rho_{k+1})\\
  &\leq \ve \Tr (\rho - \sigma)_+\\
  &= \ve \frac12 \norm{\rho - \sigma}{1}
\end{aligned}\end{equation}
for all $k \in \{0, \ldots, n-1\}$, and the triangle inequality then gives
\begin{equation}\begin{aligned}
  T(\rho,\sigma) &= T(\rho_0, \rho_n)\\
  &\leq T(\rho_0, \rho_1) + \cdots + T(\rho_{n-1},\rho_n)\\
  &\leq \ve\frac12 \norm{\rho - \sigma}{1} + \cdots + \ve \frac12 \norm{\rho - \sigma}{1}\\
  &= n \ve \,\frac12 \norm{\rho - \sigma}{1}\\
  &=  \frac12 \norm{\rho - \sigma}{1},
\end{aligned}\end{equation}
which is what was to be shown.
\end{proof}

\medskip \noindent \textbf{Acknowledgments.} \,---\, I am grateful to Marco Tomamichel for helpful and inspiring discussions.

%%%%%%%%%%%%%%%%%%%%%%%%%%%%%%%%%%%%%%%%%%%%%%%%%%%%%%%%%%%%%%%%%

%%%%%%%%%%%%%%%%%%%%%%%%%%%%%%%%%%%%%%%%%%%%%%%%%%%%%%%%%%%%%%%%%

 \bibliographystyle{../apsca}
 \bibliography{../main}

%%%%%%%%%%%%%%%%%%%%%%%%%%%%%%%%%%%%%%%%%%%%%%%%%%%%%%%%%%%%%%%%%

\appendix

\section{Proof of the variational form of maximal trace distance}\label{app:matsu}

\begin{lemma}[{\cite{matsumoto_2018}}]
It holds that\vspace*{-.5\baselineskip}
\begin{equation}\begin{aligned}
    T_{\max}(\rho,\sigma) &\coloneqq \inf \lset \frac12 \norm{p - q}{1}  \bar \N(p) = \rho,\; \N(q) = \sigma,\; \N \in \mathrm{CPTP} \rset\\
    %&\hphantom{:}= \frac12 \Tr \rho + \frac12 \Tr \sigma - \sup \lset \Tr M \bar M \geq 0,\; \rho \geq M,\; \sigma \geq M \rset\\
    &\hphantom{:}= \inf \lset \Tr Q \bar Q \geq 0,\; \rho - \sigma \leq Q \leq \rho \rset.
\end{aligned}\end{equation}
\end{lemma}
\begin{proof}
Consider any feasible solution $(\N, p, q)$ with $p, q$ being probability distributions on a finite alphabet $\mathcal{X}$ and $\N$ a channel such that $\N(p) = \rho$ and $\N(q) = \sigma$; following~\cite{matsumoto_2018}, we will refer to any tuple $(\N, p, q)$ as a reverse test. 
For some choice of $Q \geq 0$, define a modified reverse test $(\N', p', q')$ with $p', q' : \{ 0, 1, 2\} \to [0,1]$ as follows:
\begin{alignat}{3}
    \N'(\proj{0}) &= \frac{\rho - Q}{\Tr (\rho - Q)},\quad  &\N'(\proj{1}) &= \frac{Q}{\Tr Q}, \quad &\N'(\proj{2}) &= \frac{\sigma + Q - \rho}{\Tr (\sigma + Q - \rho)},\nonumber\\
    p'(0) &= \Tr (\rho - Q),  &p'(1) &= \Tr Q, & p'(2) &= 0, \label{eq:construction}\\
    q'(0) &= \Tr (\rho - Q),  &q'(1) &= 0,  &q'(2) &= \Tr (\sigma + Q - \rho).\nonumber
\end{alignat}
One can notice that the conditions $\N'(p') = \rho$ and $\N'(q') = \sigma$ are indeed satisfied, and that $\N'$ is a valid channel as long as $\rho \geq Q$ and $Q \geq \rho - \sigma$. Furthermore, one easily verifies that
\begin{equation}\begin{aligned}
    \frac12 \norm{p' - q'}{1} &= \sum_{i=0}^2 \big( p'(i) -  q'(i)\big)_+ \\
    &= 0 + \Tr Q + 0.
\end{aligned}\end{equation}
Notice now that, for any feasible reverse test $(\N, p, q)$, we can define
\begin{equation}\begin{aligned}
  Q \coloneqq \sum_{x\in\mathcal{X}} \big(p(x) - q(x)\big)_+ \; \N(\proj{x}),
\end{aligned}\end{equation}
which indeed satisfies $\rho - \sigma \leq Q \leq \rho$ since $\N(p) = \rho$ and $\N(q) = \sigma$, and furthermore $\Tr Q = \frac12 \norm{p-q}{1} = \frac12 \norm{p'-q'}{1}$. This means that any feasible reverse test can be turned into one of the form~\eqref{eq:construction} with the same feasible optimal value. Thus
\begin{align}
  T_{\max}(\rho,\sigma) &= \inf \lset \frac12 \norm{p - q}{1}  \bar \N(p) = \rho,\; \N(q) = \sigma,\; \N \in \mathrm{CPTP} \rset \nonumber\\
  &= \inf \lset \frac12 \norm{p' - q'}{1}  \bar p', q' \text{ as in~\eqref{eq:construction}} \rset\\
  &= \inf \lset \Tr Q \bar Q \geq 0,\; \rho - \sigma \leq Q \leq \rho \rset. \tag*{\qedhere}
\end{align}
\end{proof}

%%%%%%%%%%%%%%%%%%%%%%%%%%%%%%%%%%%%%%%%%%%%%%%%%%%%%%%%%%%%%%%%%
%%%%%%%%%%%%%%%%%%%%%%%%%%%%%%%%%%%%%%%%%%%%%%%%%%%%%%%%%%%%%%%%%
%%%%%%%%%%%%%%%%%%%%%%%%%%%%%%%%%%%%%%%%%%%%%%%%%%%%%%%%%%%%%%%%%
%%%%%%%%%%%%%%%%%%%%%%%%%%%%%%%%%%%%%%%%%%%%%%%%%%%%%%%%%%%%%%%%%
%%%%%%%%%%%%%%%%%%%%%%%%%%%%%%%%%%%%%%%%%%%%%%%%%%%%%%%%%%%%%%%%%
%%%%%%%%%%%%%%%%%%%%%%%%%%%%%%%%%%%%%%%%%%%%%%%%%%%%%%%%%%%%%%%%%
%%%%%%%%%%%%%%%%%%%%%%%%%%%%%%%%%%%%%%%%%%%%%%%%%%%%%%%%%%%%%%%%%

\end{document}